%% file: main.tex
\documentclass[conference,letterpaper]{IEEEtran}
\usepackage[utf8]{inputenc}
\usepackage[T1]{fontenc}
\usepackage{url}
\usepackage{cite}
\usepackage[cmex10]{amsmath}
\usepackage{amssymb,booktabs}
\usepackage{tikz}

\newtheorem{theorem}{Theorem}
\newtheorem{lemma}{Lemma}
\newtheorem{proposition}{Proposition}
\newtheorem{definition}{Definition}
\newtheorem{assumption}{Assumption}
\newcommand{\R}{\mathbb R}

\newcommand{\E}{\mathbb E}
\newcommand{\col}{\operatorname{col}}
\newcommand{\dist}{\operatorname{dist}}
\newcommand{\cV}{\mathcal V}

\begin{document}
\title{Optimal MSE Decay Exponent for Distributed State Estimation Over Gaussian Networks at High SNR}
\author{\IEEEauthorblockN{Zhenyu Li$^\dagger$, Mengyan Sun$^\dagger$, Xinming Yu, Ming Lei, and Songfu Cai}
\IEEEauthorblockA{College of Information Science and Electronic Engineering,\\
Zhejiang University, Hangzhou, China\\
E-mail: \{3240102162, mysun, yuxinming, lm1029, sfcai\}@zju.edu.cn}}
\maketitle
\begingroup
\renewcommand{\thefootnote}{\ensuremath{\dagger}}
\footnotetext{Equal contribution.}
\endgroup
\thispagestyle{empty}
\pagestyle{empty}

\begin{abstract}
We study distributed state estimation for a discrete-time linear time-invariant dynamical system over a strongly connected Gaussian network. Each node
obtains partial local measurements of the dynamical system and exchanges information over noisy aggregated
channels subject to a power constraint. We characterize the optimal asymptotic
mean-square error (MSE) decay exponent $r^\star(\rho)$ over all causal schemes. At high signal-to-noise ratio (SNR) $\rho$, the upper and lower
bounds on the MSE decay exponent match to first order.
Specifically, we prove that $\frac{\ln\rho}{d}-O(\ln\ln\rho)\le r^\star(\rho)\le \frac{\ln\rho}{d}+O(1)$, so $r^\star(\rho)/\ln\rho\to 1/d$ as $\rho\to\infty$, where $d>0$ is the maximum dimension of a locally unobservable persistent subspace over all nodes. 
The converse combines an orthogonal decomposition of the initial state at a bottleneck node with conditional mutual information and Gaussian maximum-entropy bounds.
For achievability, we construct a deterministic causal scheme that 
combines block amplify-and-forward relaying with convolutional coding
of quantized local projections and minimum Euclidean distance decoding over an expanding box.
\end{abstract}

\input{1_introduction}

\input{2_system_model}
\input{3_proposed_theorem}

\input{4_achievablity}

\input{6_conclusion}

\clearpage
\IEEEtriggeratref{13}
\bibliographystyle{IEEEtran}
\bibliography{ref}
\end{document}

%% file: 1_introduction.tex
\section{Introduction}
In distributed state estimation, nodes use local state measurements and
information received from neighboring nodes to estimate the state of a common
dynamical system~\cite{sundaram}. The accuracy of these estimates depends
on the communication scheme and the channels over which nodes exchange
information~\cite{liu1,liu2025}. Prior work has examined both the conditions
under which estimation errors remain bounded~\cite{liu1,liu2,zafzouf}
and error decay rates~\cite{liberzon,como,comodahleh}.

One question is how much information needs to be transmitted per unit time
for decentralized stabilization or state estimation~\cite{nair,liberzon}. For noisy networks, Liu \emph{et al.} derived a sufficient condition and
a necessary condition on the network's sensing and communication
capabilities for distributed estimation errors to remain
bounded~\cite{liu1,liu2}. Zafzouf \emph{et al.}
characterized uniformly bounded estimation over a multiple access channel
in terms of its zero-error capacity region~\cite{zafzouf}. Zaidi \emph{et al.} studied stabilization over Gaussian relay
networks~\cite{zaidi}, and Cai and Lau analyzed the tail of the state estimation mean-square
error (MSE) distribution under random multiple access~\cite{cailau}.

Another question is what information each node needs to receive given
its own local state measurements. Broadcast coding can exploit side information
available at the receivers~\cite{tuncel,natarajan}. Yassaee and Aref
derived conditions for reliable multicast of correlated discrete
sources over cooperative relay networks~\cite{yassaee}. For Gaussian
multicast, noisy network coding gives achievable rates~\cite{lim}.
Bounds on how fast the MSE decays over time have been derived for
sequential estimation over a point-to-point digital channel~\cite{como}
and for distributed function computation over networks of independent
discrete memoryless channels~\cite{comodahleh}. However, these works do not address a fundamental question: What is the fastest possible MSE decay rate achievable by causal schemes over noisy wireless networks under a power constraint?

To characterize this limit, we study distributed state estimation over
strongly connected Gaussian networks at high signal-to-noise ratio (SNR). The main contributions are summarized as follows.
\begin{itemize}
\item \textbf{Optimal MSE decay exponent at high SNR.}
For a collectively observable system and a strongly
connected graph with fixed positive link weights, we show that the optimal distributed state estimation
MSE decay exponent $r^\star(\rho)$ satisfies $\frac{\ln\rho}{d}-O(\ln\ln\rho)\le r^\star(\rho)\le \frac{\ln\rho}{d}+O(1)$ at high SNR. Here $d$ is the maximum dimension of a locally unobservable persistent subspace over all nodes. The upper and lower bounds are asymptotically tight to first order.
\item \textbf{Information theoretic converse.}
At a bottleneck node with $d$ locally unobservable persistent directions, we use conditional
mutual information to lower bound the information required to achieve
a given distributed state estimation MSE decay exponent. Comparing this requirement with the
information available from one scalar reception per slot gives an
upper bound $\frac{\ln\rho}{d}+O(1)$ for all admissible causal schemes.

\item \textbf{Deterministic achievability with coded relaying.}
We propose a causal deterministic scheme that combines block amplify-and-forward relaying with convolutional coding
of quantized local projections. The nodes encode the locally observable persistent state projections and decode by minimizing Euclidean distance over an expanding box. Using a uniform separation bound for competing reception histories, we show that the scheme achieves a distributed state estimation MSE decay exponent of at least $\frac{\ln\rho}{d}-O(\ln\ln\rho)$ at high SNR.
\end{itemize}

The paper is organized as follows. Section~\ref{sec:model} formulates the estimation problem.
Section~\ref{sec:result} presents the main result and proves the converse,
and Section~\ref{sec:ach} establishes achievability. Section~\ref{sec:conclusion} concludes the paper.

\noindent\emph{Notation.} We use $\operatorname{im}$, $\ker$, and $\operatorname{rank}$ for the image, kernel, and rank of a matrix, $\dim\mathcal X$ for the dimension of a subspace, and $\col$ for vertical stacking. We use $\|\cdot\|_2$ for the Euclidean or spectral norm, $\|\cdot\|_\infty$ for the maximum norm, and $\ln$ for the natural logarithm, with $-\ln0=+\infty$. A history $a^k$ contains samples from slot $0$ to $k$, with $a^{-1}$ empty.
For a matrix $\mathbf{M}$, $[\mathbf{M}]_{i,j}$ denotes the entry in row $i$ and column $j$.

%% file: 2_system_model.tex
\section{System Model and Distributed State Estimation Objective}\label{sec:model}
Consider a discrete-time linear time-invariant (LTI)
dynamical system described by
\begin{equation}
 \mathbf{x}(k+1)=\mathbf{A}\mathbf{x}(k),\quad \mathbf{y}_i(k)=\mathbf{C}_i \mathbf{x}(k),\quad k\in\mathbb Z_{\ge0}.
 \label{eq:plant}
\end{equation}
Here $\mathbf{x}(k)\in\R^N$ is the plant state and $\mathbf{y}_i(k)\in\R^{c_i}$ is node $i$'s local state measurement. The matrices $\mathbf{A}\in\mathbb{R}^{N\times N}$ and $\mathbf{C}_i\in\mathbb{R}^{c_i\times N}$ are the state transition matrix and node $i$'s local state measurement matrix, respectively. The unknown initial state $\mathbf{x}(0)$ follows a Gaussian distribution $\mathcal{N}(\boldsymbol{\mu}_0,\boldsymbol{\Sigma}_0)$ with $\boldsymbol{\Sigma}_0\succ\mathbf{0}$.

The plant is monitored by $M$ sensing nodes indexed by
$\mathcal V\triangleq\{1,\ldots,M\}$. The communication links form a strongly
connected directed graph $\mathcal G\triangleq(\mathcal V,\mathcal E)$. The edge set
$\mathcal E\subseteq\mathcal V\times\mathcal V$ specifies
the directed links between nodes.  Let
$\mathcal N_i\triangleq\{j:(j,i)\in\mathcal E\}$ denote the one-hop neighbor set of node $i$, where $(j,i)$ denotes the link from node $j$ to node $i$. At time slot $k$, each node $i\in\mathcal V$ broadcasts its data $s_i(k)\in\mathbb{R}$ to its neighbors and receives the aggregated data~\cite{lim}
\begin{equation}
 z_i(k)=\sum_{j\in\mathcal N_i}w_{ij}s_j(k)+v_i(k),
 \label{eq:radio}
\end{equation}
where $w_{ij}>0$ is a fixed known channel weight, and $v_i(k)\sim\mathcal N(0,\sigma^2)$ is independent and identically distributed (i.i.d.) Gaussian channel noise. If $(j,i)\notin \mathcal{E}$ or $i=j$, $w_{ij}=0$. The average transmit power of each node satisfies $\E[|s_i(k)|^2]\le P$, and $\rho=P/\sigma^2$ denotes the transmission SNR.

Let $\hat{\mathbf{x}}_i(k)$ denote node $i$'s estimate of $\mathbf{x}(k)$, and $\mathcal{M}_{\max}(k)\triangleq\max_{i\in\mathcal{V}}\E[\|\hat{\mathbf{x}}_i(k)-\mathbf{x}(k)\|_2^2]$ denote the maximum distributed state estimation MSE across the network, where the expectation is over $\mathbf{x}(0)$ and the channel noise. An admissible causal scheme $\pi$
consists of deterministic Borel-measurable encoder and decoder maps such that $s_i(k)$ is a function of $(\mathbf{y}_i^k, z_i^{k-1})$ satisfying $\E[|s_i(k)|^2]\le P$ and $\hat{\mathbf{x}}_i(k)$ is a function of $(\mathbf{y}_i^k, z_i^k)$. 
\begin{definition}
The optimal distributed state estimation MSE decay exponent at SNR $\rho$ is defined as
\begin{equation}
 r^\star(\rho)\triangleq\sup_{\pi}
  \liminf_{k\to\infty}-\frac{1}{k}\ln \mathcal{M}_{\max}(k),
 \label{eq:criterion}
\end{equation}
where the supremum is taken over all admissible causal schemes $\pi$.
\end{definition}

To identify which state directions affect $r^\star(\rho)$, define the persistent subspace $\mathcal X=\operatorname{im}\mathbf{A}^N$, where $N$ is the dimension of the dynamical system in \eqref{eq:plant}. Since $\mathbf A\mathcal X=\operatorname{im}\mathbf A^{N+1}
=\mathcal X$, the restriction of $\mathbf A$ to $\mathcal X$
is invertible. Thus $\R^N=\mathcal X\oplus\ker\mathbf A^N$,
and the component of $\mathbf x(0)$ in $\ker\mathbf A^N$
vanishes under $\mathbf A^k$ for all $k\ge N$. Let $\mathbf{O}_i=\col_{h=0}^{N-1}\mathbf{C}_i\mathbf{A}^h$ be sensor $i$'s observability matrix. Define
\begin{equation}
 \mathcal K_i=\mathcal X\cap\ker \mathbf{O}_i,\quad
 d_i=\dim\mathcal K_i,\quad d=\max_{i\in\cV}d_i .
 \label{eq:dim}
\end{equation}
By the Cayley--Hamilton theorem~\cite{axler}, $\ker\mathbf{O}_i$ is
$\mathbf{A}$-invariant, so initial state differences in $\mathcal K_i$ do not change the measurement $\mathbf{y}_i(k)$. Thus $d_i$ counts the independent directions that node $i$ needs to resolve through communication. If $d=0$, then $\mathbf{A}^N\ker\mathbf{O}_i\subseteq\mathcal K_i
=\{\mathbf{0}\}$ for every $i$, so each node can recover $\mathbf{x}(k)$
exactly for all $k\ge N$ from its first $N$ local measurements. Hence we consider the non-trivial case $d>0$.
\begin{assumption}
\label{ass:obs}
The persistent state is collectively observable across the network, i.e., $\bigcap_{i\in\mathcal V}\mathcal K_i=\{\mathbf{0}\}$.
\end{assumption}

%% file: 3_proposed_theorem.tex
\section{Main Result}\label{sec:result}
The main result provides first-order asymptotically tight upper and lower bounds on $r^\star(\rho)$ at high SNR. We prove the converse in this section, and the next section establishes achievability.

\begin{theorem}\label{th:main}
Under Assumption~\ref{ass:obs} with $d>0$, for sufficiently large $\rho$, the optimal MSE decay exponent $r^\star(\rho)$ satisfies
\begin{equation}
 \frac{\ln\rho}{d}-O(\ln\ln\rho)\le r^\star(\rho)
       \le\frac{\ln\rho}{d}+O(1).\label{eq:gap}
\end{equation}
In particular, 
\begin{equation}
    \lim_{\rho\to\infty}\frac{r^\star(\rho)}{\ln\rho}=\frac{1}{d}.
\end{equation}
\end{theorem}

\begin{IEEEproof}
Fix $r<r^\star(\rho)$ and choose an admissible causal scheme $\pi$
such that $\mathcal{M}_{\max}(k)\le e^{-rk}$ for all sufficiently large $k$.
Choose a node $i$ with $d_i=d$, and let
$\operatorname{proj}_{\mathcal K_i}$ denote the orthogonal projection
onto $\mathcal K_i$.
We decompose the initial state as
$\mathbf{x}(0)=\mathbf{x}_\parallel+\mathbf{x}_\perp$, where
$\mathbf{x}_\parallel\triangleq\operatorname{proj}_{\mathcal K_i}\mathbf{x}(0)\in\mathcal K_i$
and $\mathbf{x}_\perp\triangleq\mathbf{x}(0)-\mathbf{x}_\parallel\in\mathcal K_i^\perp$.
Since $\mathcal K_i\subseteq\ker\mathbf O_i$ and $\ker\mathbf O_i$ is
$\mathbf A$-invariant, $\mathbf{x}_\perp$ determines all local measurements at node $i$.
Thus $\mathbf{x}_\perp$ and $z_i^k\triangleq(z_i(0),\ldots,z_i(k))$
determine $\hat{\mathbf{x}}_i(k)$.

Let $\mathbf A_i\triangleq\mathbf A|_{\mathcal K_i}$ denote the
restriction of $\mathbf A$ to $\mathcal K_i$. Since
$\mathbf{A}\mathcal K_i\subseteq\mathcal K_i$ and $\mathbf{A}$ is invertible on $\mathcal X$, $\mathbf{A}_i$ is invertible.
The conditional covariance of $\mathbf{x}_\parallel$ given
$\mathbf{x}_\perp$ is positive definite on $\mathcal K_i$ since
$\boldsymbol{\Sigma}_0\succ\mathbf 0$. Thus
$h(\mathbf{x}_\parallel\mid\mathbf{x}_\perp)$ is finite, and
\begin{equation}
     h(\mathbf A_i^k\mathbf{x}_\parallel\mid\mathbf{x}_\perp)
    =h(\mathbf{x}_\parallel\mid\mathbf{x}_\perp)+k\ln|\det\mathbf A_i|,
\end{equation}
 where \(h(\cdot)\) denotes differential entropy in orthonormal coordinates
on $\mathcal K_i$. Since
$\mathbf{x}(k)=\mathbf A_i^k\mathbf{x}_\parallel+\mathbf A^k\mathbf{x}_\perp$,
projecting $\hat{\mathbf{x}}_i(k)-\mathbf A^k\mathbf{x}_\perp$ onto
$\mathcal K_i$ gives an estimate of $\mathbf A_i^k\mathbf{x}_\parallel$.
For all sufficiently large $k$, its MSE satisfies
\begin{equation}
 \E[\|\operatorname{proj}_{\mathcal K_i}
    (\mathbf{x}(k)-\hat{\mathbf{x}}_i(k))\|_2^2]
    \le \mathcal{M}_{\max}(k)\le e^{-rk}.
\end{equation}
By translation invariance of differential entropy, $\mathbf A_i^k\mathbf{x}_\parallel$
and its estimation error have the same entropy given $z_i^k$ and
$\mathbf{x}_\perp$. Dropping the conditioning and applying the Gaussian
maximum-entropy bound, we obtain
\begin{equation}
\begin{aligned}
  h(\mathbf A_i^k\mathbf{x}_\parallel\mid z_i^k,\mathbf{x}_\perp)
 &\le h(\operatorname{proj}_{\mathcal K_i}
         (\mathbf{x}(k)-\hat{\mathbf{x}}_i(k)))\\
 &\le \frac{d}{2}\ln(2\pi e/d)-\frac{kdr}{2}.
\end{aligned}
\end{equation}
Since $\mathbf A_i^k$ is invertible, the entropy bounds give
\begin{equation}
\begin{aligned}
 I(\mathbf{x}_\parallel;z_i^k\mid\mathbf{x}_\perp)
 &=I(\mathbf A_i^k\mathbf{x}_\parallel;z_i^k\mid\mathbf{x}_\perp)\\
 &\ge k\big[dr/2+\ln|\det\mathbf{A}_i|\big]-O(1).
\end{aligned}
\label{eq:mutual_information_lower_bound}
\end{equation}

Let $w_i=\sum_{j\in\mathcal N_i}w_{ij}$. Due to the transmit power constraint, the received signal power is bounded by $Pw_i^2$. 
By causality and independence of the channel noise from $\mathbf{x}(0)$, the noise $v_i(\ell)$ is independent of the
inputs in slot $\ell$, $\mathbf{x}(0)$, and $z_i^{\ell-1}$. Hence
$\operatorname{Var}(z_i(\ell))\le Pw_i^2+\sigma^2$ and
$h(z_i(\ell)\mid\mathbf{x}(0),z_i^{\ell-1})\ge h(v_i(\ell))$.
The chain rule and the Gaussian entropy bound give
\begin{equation}
    \begin{aligned}
     &I(\mathbf{x}_\parallel;z_i^k\mid\mathbf{x}_\perp)
     =\sum_{\ell=0}^{k}I(\mathbf{x}_\parallel;z_i(\ell)\mid
         z_i^{\ell-1},\mathbf{x}_\perp)\\
     &\le \sum_{\ell=0}^{k}[h(z_i(\ell))-h(v_i(\ell))]\le \frac{k+1}{2}\ln(1+\rho w_i^2).
    \end{aligned}
    \label{eq:mutual_information_upper_bound}
\end{equation}
Combining \eqref{eq:mutual_information_lower_bound} and \eqref{eq:mutual_information_upper_bound}, we obtain
\begin{equation}
    r\le
\frac{k+1}{kd}\ln(1+\rho w_i^2)
-\frac{2}{d}\ln|\det\mathbf A_i|
+O\!\left(\frac1k\right).
\end{equation}
Letting $k\to\infty$ and then taking the supremum over all $r<r^\star(\rho)$ yields the upper bound in~\eqref{eq:gap}. The lower bound is proved in Section~\ref{sec:ach}.
\end{IEEEproof}

%% file: 4_achievablity.tex
\section{Achievability Proof}\label{sec:ach}
We establish the lower bound in~\eqref{eq:gap} using a deterministic
causal scheme. Lemma~\ref{lem:transfer} characterizes the effective
channel induced by block amplify-and-forward relaying. The nodes
encode the persistent state information in their local measurements
and decode by minimizing the squared Euclidean distance.
Lemma~\ref{lem:dist} bounds the probability of insufficient separation
between competing reception histories under random coding. An appropriate choice of
block and quantization parameters then lets us fix a single deterministic
code that provides the required separation for all nodes and delays. Proposition~\ref{prop:ach} bounds the resulting MSE and completes the achievability proof.

\subsection{Block Amplify-and-Forward and Effective Channel}
In our proposed achievable scheme, each node transmits data block by block, each block consisting of $T$ data slots and $D=M-1$ propagation slots. During the initial $N$ slots, each node collects its local measurements and remains silent, i.e., $s_i(k)=0$ for $0\le k<N$. Let $b$ denote the block index. The block $b$ starts at time slot $k_b\triangleq N+(b-1)(T+D)$, and by slot $k$ the number of completed blocks is
\begin{equation}
    b(k)\triangleq\max\!\left\{0,\left\lfloor\frac{k-N+1}{T+D}\right\rfloor\right\}.
\end{equation}
In block $b$, node $i$ maintains a data vector $\mathbf{u}_{i,b}\in[0,1)^T$ with entries $u_{i,b}(q)$ ($0\le q<T$), padded with $u_{i,b}(q)=0$ for $T\le q<T+D$. For $0\le q<T+D$, node $i$ transmits
\begin{equation}
 s_i(k_b+q)=\tfrac14\sqrt P\,u_{i,b}(q)+\beta\bar z_{i,b}(q-1),
 \label{eq:af}
\end{equation}
where $\bar z_{i,b}(-1)=0$ and $\bar z_{i,b}(q)\triangleq z_i(k_b+q)$ for $q\ge0$. This scheme combines scalar amplify-and-forward~\cite{maric} with wireless signal superposition~\cite{katti}. Let $\mathbf{W}\triangleq [w_{ij}]\in\R_{\ge 0}^{M\times M}$ be the channel weight matrix and $w\triangleq\max_i\sum_jw_{ij}$. Choose the relay gain $\beta>0$ so that $\beta(w+1)\le1/2$ and $\|\beta \mathbf{W}\|_2\le1/2$. For $\rho\ge1$, the power constraint $\E[|s_i(k)|^2]\le P$ holds for every node $i$ and slot $k$.
Specifically, $\E[|s_i(k_b)|^2]\le P/16$ since $\bar z_{i,b}(-1)=0$ at $q=0$.
For $q\ge1$, suppose all nodes satisfy the power constraint at
slot $k_b+q-1$. Applying Minkowski's inequality to \eqref{eq:radio}
and \eqref{eq:af} and using $\sigma\le\sqrt P$ for $\rho\ge1$
and $\beta(w+1)\le1/2$ gives
\begin{equation}
    \sqrt{\mathbb E[|s_i(k_b+q)|^2]}
    \le \frac{\sqrt P}{4}+\beta(w\sqrt P+\sigma)
    \le \frac34\sqrt P
    \le \sqrt P .
\end{equation}

\begin{lemma}\label{lem:transfer}
Stack the normalized receptions as $\mathbf{r}_{i,b}\triangleq\frac{1}{\sqrt P}\bigl(z_i(k_b),\ldots,z_i(k_b+T+D-1)\bigr)^\top\in\R^{T+D}$. Under~\eqref{eq:af},
\begin{equation}
 \mathbf{r}_{i,b}=\sum_j \mathbf{H}_{ij}\mathbf{u}_{j,b}+\rho^{-1/2}\boldsymbol{\xi}_{i,b},
 \label{eq:transfer}
\end{equation}
where $\mathbf{H}_{ij}\in\mathbb{R}^{(T+D)\times T}$ is 
\begin{equation}
    [\mathbf H_{ij}]_{q,p}=
    \begin{cases}
        0, & q<p,\\
        \dfrac{\beta^{q-p}}{4}[\mathbf W^{q-p+1}]_{i,j}, & q\ge p,
    \end{cases}
    \label{eq:element_of_H}
\end{equation}
and the effective noise $\boldsymbol{\xi}_{i,b}\in\R^{T+D}$ has entries
\begin{equation}
    [\boldsymbol{\xi}_{i,b}]_q
    =\sum_{p=0}^{q}\sum_{j\in\mathcal V}
    [(\beta\mathbf W)^{q-p}]_{i,j}\frac{v_j(k_b+p)}{\sigma}.
    \label{eq:relay_noise}
\end{equation}
The vectors $\boldsymbol{\xi}_{i,b}\sim\mathcal{N}(\mathbf{0}, \boldsymbol{\Sigma}_i)$ are i.i.d.\ Gaussian noise vectors across blocks with $\mathbf{0}\prec\boldsymbol{\Sigma}_i\preceq4\mathbf{I}$. 
Moreover, for every $j\neq i$, $\mathbf{H}_{ij}$ contains a $T\times T$ lower triangular submatrix with diagonal $a_{ij}=\tfrac14\beta^{\operatorname{dist}(j,i)-1}
[\mathbf W^{\operatorname{dist}(j,i)}]_{i,j}>0$, where $\dist(j,i)$ denotes the shortest path distance from node $j$ to
node $i$.
\end{lemma}

\begin{IEEEproof}
Substituting~\eqref{eq:af} into~\eqref{eq:radio} gives
\begin{equation}
\begin{aligned}
 \bar z_{i,b}(q)
 &=\sum_j w_{ij}\big(\tfrac{\sqrt P}{4}u_{j,b}(q)
 +\beta\bar z_{j,b}(q-1)\big)+v_i(k_b+q).
\end{aligned}
\end{equation}
Iterating from the block reset and dividing by $\sqrt P$ gives
the entries of $\mathbf{H}_{ij}$ in~\eqref{eq:element_of_H}.
Since $\sigma/\sqrt P=\rho^{-1/2}$, the noise terms give
\eqref{eq:relay_noise} and hence~\eqref{eq:transfer}.

For each $i$, \eqref{eq:relay_noise} expresses
$\boldsymbol{\xi}_{i,b}$ as a linear combination of the Gaussian noise
samples in block $b$. Since distinct blocks contain disjoint sets of i.i.d.\ noise samples,
the vectors $\boldsymbol{\xi}_{i,b}$ are i.i.d.\ Gaussian across blocks. 

For $0\le p\le q<T+D$, the normalized noise vector at slot $p$
contributes to entry $q$ of $\boldsymbol{\xi}_{i,b}$ through the
$i$th row of $(\beta\mathbf W)^{q-p}$. For a fixed delay $q-p$,
shifting the noise sequence and preserving only entries within the block
do not increase its Euclidean norm. The contribution to $\boldsymbol{\xi}_{i,b}$ at this delay thus has
Euclidean norm at most $\|(\beta\mathbf W)^{q-p}\|_2
\big(
\sum_{k=k_b}^{k_b+T+D-1}
\sum_{j\in\mathcal V}
\left|\frac{v_j(k)}{\sigma}\right|^2
\big)^{1/2}$. Summing the contributions over all delays and applying the triangle inequality and the geometric series bound gives
\begin{equation}
    \|\boldsymbol{\xi}_{i,b}\|_2
    \le \frac{1}{1-\|\beta\mathbf W\|_2}
    \Bigg(
        \sum_{k=k_b}^{k_b+T+D-1}
        \sum_{j\in\mathcal V}
        \left|\frac{v_j(k)}{\sigma}\right|^2
    \Bigg)^{1/2}.
\end{equation}
Since the normalized noises have identity covariance, $\lambda_{\max}(\boldsymbol{\Sigma}_i)\le (1-\|\beta\mathbf W\|_2)^{-2}\le 4$. By~\eqref{eq:relay_noise}, the coefficients of $v_i(k_b+p)/\sigma$
in $[\boldsymbol{\xi}_{i,b}]_q$ form a unit lower triangular matrix.
Since this matrix is invertible, the noise component from node $i$ has a positive definite covariance. By independence across nodes, the other nodes add positive semidefinite terms to $\boldsymbol{\Sigma}_i$, yielding $\mathbf 0\prec\boldsymbol{\Sigma}_i\preceq4\mathbf I$.

For $j\ne i$, select the rows indexed by
$q=\dist(j,i)-1,\ldots,\dist(j,i)+T-2$ and all $T$ columns of
$\mathbf{H}_{ij}$. A shortest directed path between distinct nodes has
at most $M-1$ links, so $1\le\dist(j,i)\le D$ and these rows lie within the
block. Entries above the diagonal satisfy
$q-p<\dist(j,i)-1$ and vanish by~\eqref{eq:element_of_H}
and the definition of $\dist(j,i)$. On the diagonal, $q-p=\dist(j,i)-1$, so~\eqref{eq:element_of_H}
gives the entry $a_{ij}$. A shortest path contributes a positive
term to $[\mathbf W^{\dist(j,i)}]_{i,j}$, so $a_{ij}>0$.
\end{IEEEproof}

\subsection{Local Encoding and Minimum Distance Decoding}
We first identify the persistent state information available locally to each node after the initial $N$ slots.
Let $\mathbf{P}_{\mathcal X}$ denote the projection onto $\mathcal X$
along $\ker\mathbf{A}^N$, so that $\mathbf{x}(k)=\mathbf{A}^k\mathbf{P}_{\mathcal X}\mathbf{x}(0)$ for all $k\ge N$.
For each node $i\in\mathcal{V}$, choose a matrix $\mathbf{B}_i\in\R^{m_i\times N}$ whose $m_i\triangleq\operatorname{rank}(\mathbf{O}_i\mathbf{P}_{\mathcal X})$ rows form a basis of the row space of $\mathbf{O}_i\mathbf{P}_{\mathcal X}$.  
Since $\mathbf{A}$ is invertible on $\mathcal X$ and nilpotent on $\ker\mathbf{A}^N$, its minimal polynomials on these two $\mathbf{A}$-invariant subspaces are coprime. Hence $\mathbf{P}_{\mathcal X}$ is a polynomial in $\mathbf{A}$ and leaves $\ker\mathbf{O}_i$ invariant. 
Consequently, $\ker\mathbf{O}_i\subseteq\ker(\mathbf{O}_i\mathbf{P}_{\mathcal X})$, so $\mathbf{B}_i\mathbf{x}(0)$ is a deterministic linear function of the first $N$ local measurements $\mathbf{O}_i\mathbf{x}(0)$. By construction, $\mathbf{B}_i\mathbf{P}_{\mathcal X}=\mathbf{B}_i$ and $\mathcal X\cap\ker\mathbf{B}_i=\mathcal K_i$. Assumption~\ref{ass:obs} implies that the stacked matrix $\mathbf{B}\triangleq\operatorname{col}_{i\in\mathcal{V}}\mathbf{B}_i$ is injective on $\mathcal X$ and therefore admits a bounded left inverse on $\mathcal X$.

Motivated by distributed source coding~\cite{sw,cn,exchange}
and quantization with side information~\cite{mayekar}, node $i$
quantizes $\mathbf{B}_i\mathbf{x}(0)$ directly.
Fix an integer subdivision factor $F\ge 2$ and a family of code matrices $\mathbf{L}_{i,b'}\in[0,1)^{T\times m_i}$ for $i\in\mathcal{V}$ and $b'\ge 0$.
For the random coding analysis, the entries of all $\mathbf{L}_{i,b'}$
are drawn independently and uniformly from $[0,1)$. The same matrices
are reused across blocks, as in convolutional coding~\cite{sukhavasi}.
In block $b\ge 1$, each node $i$ with $m_i>0$ forms the integer quantization index and block data vector
\begin{equation}
    \begin{aligned}
         \mathbf{q}_{i,b}(\mathbf{x}(0))&=\lfloor F^b\mathbf{B}_i\mathbf{x}(0)\rfloor,\\
         \mathbf{u}_{i,b}(\mathbf{x}(0))&=\Big\{\sum_{b'=0}^{b-1} \mathbf{L}_{i,b'}\,\mathbf{q}_{i,b-b'}(\mathbf{x}(0))\Big\},
    \end{aligned}
    \label{eq:encode}
\end{equation}
where $\{\cdot\}$ denotes the coordinatewise fractional part.
The integer vector $\mathbf{q}_{i,b}(\mathbf{x}(0))$ labels the cell
containing $\mathbf{B}_i\mathbf{x}(0)$ on a grid of spacing $F^{-b}$.
If $m_i=0$, $\mathbf{q}_{i,b}(\mathbf{x}(0))$ is the empty vector and
$\mathbf{u}_{i,b}(\mathbf{x}(0))=\mathbf{0}$.

After receiving block $b$, node $i$ decodes by minimizing the squared Euclidean distance between the reception history and the noiseless reception histories predicted by the candidate states. Specifically, node $i$ first searches the candidate initial states inside an expanding box:
\begin{equation}
     \mathcal C_i(b)\triangleq\{\mathbf{x}'(0)\in\mathcal X\cap[-b,b]^N : \mathbf{B}_i\mathbf{x}'(0)=\mathbf{B}_i\mathbf{x}(0)\}.
      \label{eq:search}
\end{equation}
Since $\mathbf{B}_i\mathbf{P}_{\mathcal X}=\mathbf{B}_i$, $\mathbf P_{\mathcal X}\mathbf x(0)$ belongs to $\mathcal C_i(b)$
whenever it lies in $[-b,b]^N$. For each candidate initial state $\mathbf{x}'(0)$, node $i$ then computes the corresponding noiseless reception in block $b'=1,\ldots,b$ as $\mathbf{r}'_{i,b'}(\mathbf{x}'(0))=\sum_{j\in\mathcal{V}}\mathbf{H}_{ij}\mathbf{u}_{j,b'}(\mathbf{x}'(0))$ by~\eqref{eq:transfer} and~\eqref{eq:encode}.
Node $i$ estimates $\mathbf{P}_{\mathcal X}\mathbf{x}(0)$ by minimizing the squared Euclidean distance over $\mathcal C_i(b)$:
\begin{equation}
 \hat{\mathbf{x}}_i(0\mid b)\in\underset{\mathbf{x}'(0)\in\mathcal C_i(b)}{\arg\min}
        \sum_{b'=1}^b\|\mathbf{r}_{i,b'}-\mathbf{r}'_{i,b'}(\mathbf{x}'(0))\|_2^2 .
 \label{eq:nearest}
\end{equation}
Set $\hat{\mathbf{x}}_i(0\mid b)=\mathbf{0}$ if $\mathcal C_i(b)=\emptyset$.
Note that the bounded box has finitely many quantization index histories, and the
objective in~\eqref{eq:nearest} is constant on each feasible cell. We select
the first minimizing feasible history in lexicographic order and use a
Borel-measurable representative of its feasible cell. At slot $k$, set
$\hat{\mathbf{x}}_i(k)=\mathbf{A}^k\hat{\mathbf{x}}_i(0\mid b(k))$, or
return zero if no block has been completed.

\subsection{Separation of Competing Reception Histories}
Note that when $\mathbf P_{\mathcal X}\mathbf x(0)$ lies in the search box,
a decoding error in~\eqref{eq:nearest} occurs only if a candidate state with a different index history produces a noiseless reception history at least as close to node $i$'s receptions as the true one. To bound the probability of such errors in the next subsection, we first show that competing noiseless reception histories remain well separated.

Consider two candidate states $\mathbf{x}'_1(0),\mathbf{x}'_2(0)\in\mathcal X\cap[-b,b]^N$ for node $i$ with
$\mathbf{B}_i\mathbf{x}'_1(0)=\mathbf{B}_i\mathbf{x}'_2(0)$. Assume their 
quantization indices $(\mathbf{q}_{j,b'}(\cdot))_{j\in\mathcal{V}}$ agree for all $1\le b'\le\ell$ and first differ at block $\ell+1\le b$. 
For each block $b'$, denote the noiseless reception difference by $\Delta\mathbf{r}'_{i,b'}\triangleq\mathbf{r}'_{i,b'}(\mathbf{x}'_2(0))-\mathbf{r}'_{i,b'}(\mathbf{x}'_1(0))$. 
Let $\Delta b=b-\ell\ge1$ be the number of blocks from the first disagreement
through block $b$.
Given a separation threshold $\delta>0$ and a fraction $\tau\in(0,1)$, let 
$\mathcal B_{\Delta b}$ denote the bad event that there exist a node  
$i\in\mathcal V$, an integer $\ell\ge0$,
and a pair of states satisfying the conditions above with
$b=\ell+\Delta b$ such that
\begin{equation}
    \bigl|\{b'\in\{\ell+1,\ldots,b\} :
    \|\Delta\mathbf r'_{i,b'}\|_\infty>\delta\}\bigr|
    \le \tau\Delta b.
\end{equation}

\begin{lemma}\label{lem:dist}
There exists a constant $C>0$ such that the following claims~(a) and~(b) hold
for every integer $\Delta b\ge1$ and every $\tau\in(0,1)$.

\emph{(a) Number of quantization index difference histories.} For each node $i$, consider the ordered sequences
of quantization index differences over blocks $\ell+1,\ldots,\ell+\Delta b$
for all starts $\ell\ge0$ and all candidate pairs defined above.
With blocks indexed by their positions after $\ell$, there are at most
$e^{C\Delta b}F^{d_i\Delta b}$ distinct sequences.

\emph{(b) Probability of insufficient separation.}
Let $c=2/\min_{i\ne j}a_{ij}$, where $a_{ij}$ is given in
Lemma~\ref{lem:transfer}. If $0<c\delta<1$, then
\begin{equation}
  \Pr(\mathcal B_{\Delta b})\le\eta^{\Delta b},\quad \eta\triangleq e^{CT}F^d(c\delta)^{(1-\tau)T}.
 \label{eq:union}
\end{equation}
The probability is over the random code matrices $\mathbf{L}_{j,b'}$.
\end{lemma}

\begin{IEEEproof}
To bound $\Pr(\mathcal B_{\Delta b})$, we first count the possible quantization index
difference histories. For each history and each fixed shift pattern, we
bound the probability that too few blocks separate the candidates, then
take a union bound over all possibilities.
Fix a receiving node $i$ and let
$\Delta\mathbf{x}(0)\triangleq\mathbf{x}'_2(0)-\mathbf{x}'_1(0)$ and
let $\Delta\mathbf{q}_{j,b'}\triangleq
\mathbf{q}_{j,b'}(\mathbf{x}'_2(0))-\mathbf{q}_{j,b'}(\mathbf{x}'_1(0))$
be the index difference at node $j$ in block $b'$, for $\ell<b'\le b$.
By~\eqref{eq:encode},
\begin{equation}
 \|\Delta\mathbf{q}_{j,b'}-F^{b'-b}\mathbf{B}_j(F^b\Delta\mathbf{x}(0))\|_\infty<1 .
\end{equation}
Since $F^{b'-b}\le1$, a single $1$-net covering the possible values of
the scaled difference $F^b\Delta\mathbf{x}(0)$ suffices for all
$\Delta b$ blocks.
Both states lie in $\mathcal X$ and have the same local projection at
node $i$, so $F^b\Delta\mathbf{x}(0)\in\mathcal K_i$.
For $\ell\ge1$, the common indices in block $\ell$ give
$\|F^\ell\mathbf{B}\Delta\mathbf{x}(0)\|_\infty<1$. The bounded
left inverse of $\mathbf B$ on $\mathcal X$ and $b=\ell+\Delta b$ give
$\|F^b\Delta\mathbf{x}(0)\|_2=O(F^{\Delta b})$.
If $\ell=0$, both candidates lie in $[-b,b]^N$ with $b=\Delta b$,
so $\|\Delta\mathbf x(0)\|_2\le 2\sqrt N\,\Delta b$.
In both cases the scaled difference lies in a ball of radius
$O(\Delta b\,F^{\Delta b})$, with a constant depending only on the system.
A maximal $1$-separated subset is a $1$-net, and packing disjoint
radius-$1/2$ balls around its points bounds its size by
$O((\Delta b)^{d_i}F^{d_i\Delta b})$.
Replacing $F^b\Delta\mathbf{x}(0)$ by a net point within Euclidean
distance $1$ changes the projected term in each block by at most
$\|\mathbf{B}_j\|_2$. Together with the rounding error bound,
this confines each coordinate of $\Delta\mathbf{q}_{j,b'}$ to an
interval of length $2(1+\|\mathbf{B}_j\|_2)$. Each coordinate therefore
has a bounded number of integer values, so a net point admits at most
$e^{O(\Delta b)}$ histories across all nodes and blocks.
Multiplying by the net size and using
$\Delta b\le2^{\Delta b}$ and $d_i\le d$ gives at most
$e^{O(\Delta b)}F^{d_i\Delta b}$ index difference histories.
Since $b'-b$ depends only on the position of $b'$ within the $\Delta b$ blocks,
the same list of ordered histories covers all starts $\ell$ and all
common local measurements at node $i$.
This establishes (a) for a sufficiently large constant $C$.

For a fixed quantization index difference history, choose a node $j$ with
$\Delta\mathbf{q}_{j,\ell+1}\ne\mathbf{0}$. Then $j\ne i$ since  $\Delta\mathbf q_{i,\ell+1}=\mathbf 0$. Let
$\Delta\mathbf{u}_{j,b'}\triangleq
\mathbf{u}_{j,b'}(\mathbf{x}'_2(0))-\mathbf{u}_{j,b'}(\mathbf{x}'_1(0))$
denote the data vector difference. The indices agree through block
$\ell$, so~\eqref{eq:encode} gives
\begin{equation}
    \{\Delta\mathbf u_{j,b'}\}
    =\Big\{
    \mathbf L_{j,b'-\ell-1}\Delta\mathbf q_{j,\ell+1}
    +\sum_{b''=0}^{b'-\ell-2}
    \mathbf L_{j,b''}\Delta\mathbf q_{j,b'-b''}
    \Big\}.
\end{equation}
Conditional on the other nodes' matrices and on
$\mathbf L_{j,b''}$ for $0\le b''<b'-\ell-1$, the sum is fixed.
Since $\Delta\mathbf q_{j,\ell+1}$ is a nonzero integer vector,
each coordinate of $\mathbf L_{j,b'-\ell-1}\Delta\mathbf q_{j,\ell+1}$
has a summand that is a nonzero integer multiple of a uniform entry
independent of the other entries. Taking fractional parts gives the
conditional law
\begin{equation}
    \{\Delta\mathbf u_{j,b'}\}\sim\operatorname{Unif}([0,1)^T).
\end{equation}
This conditioning determines all earlier fractional differences,
so the vectors $\{\Delta\mathbf u_{j,b'}\}$ are i.i.d.\
over $b'=\ell+1,\ldots,b$ given the other nodes' matrices.

For $j'\in\mathcal V$ and $\ell<b'\le b$, $\Delta\mathbf u_{j',b'}\in(-1,1)^T$, so
\begin{equation}
    \Delta\mathbf u_{j',b'}-\{\Delta\mathbf u_{j',b'}\}
    =\lfloor\Delta\mathbf u_{j',b'}\rfloor\in\{-1,0\}^T.
\end{equation}
For each pattern in $\{-1,0\}^{MT\Delta b}$, substitute its shifts as
fixed offsets in the noiseless part of~\eqref{eq:transfer}. The pattern
of realized shifts recovers the actual reception differences, so the
union over patterns covers the event of insufficient separation for
this history. Given the other nodes' matrices, their contributions
are fixed by the history and the prescribed shifts. The triangular
submatrix of $\mathbf H_{ij}$ in Lemma~\ref{lem:transfer} has diagonal
$a_{ij}$. Given the preceding coordinates of $\{\Delta\mathbf u_{j,b'}\}$,
a reception difference of infinity norm at most $\delta$ restricts the
next coordinate to an interval of length at most $2\delta/a_{ij}$.
Applying this bound to all $T$ coordinates gives a probability of at
most $(2\delta/a_{ij})^T\le(c\delta)^T$ for such a block.
Insufficient separation requires at least
$(1-\tau)\Delta b$ such blocks. By conditional independence, the
probability that all blocks in any fixed subset of this size or larger
have such a small difference is at most $(c\delta)^{(1-\tau)T\Delta b}$.
Since the same matrix $\mathbf L_{j',b''}$ is used at lag $b''$ in
every block, a fixed ordered index difference history and shift
pattern yield the same shifted reception differences for every
start $\ell$. Thus the union over nodes, subsets of the $\Delta b$
block positions, shift patterns, and histories covers
$\mathcal B_{\Delta b}$ and has at most
$M\,2^{\Delta b}2^{MT\Delta b}e^{O(\Delta b)}F^{d\Delta b}$ terms.
Since $T\ge1$, we can choose the constant $C$ in (a) large enough
that the count is at most $e^{CT\Delta b}F^{d\Delta b}$.
Multiplying by $(c\delta)^{(1-\tau)T\Delta b}$ gives~\eqref{eq:union}.
\end{IEEEproof}

\subsection{Decoding Error Probability and MSE Bounds}\label{sub:state}
We now choose $T$ and $F$ so that delayed decoding errors decay fast enough to control the distributed state estimation MSE.
For sufficiently large $\rho$, choose
\begin{align}
 T&=\lceil\ln\rho\rceil,\qquad \tau=1/T,\qquad \delta=(\ln\rho)^2/\sqrt\rho,\nonumber\\
 F&=\left\lfloor\exp\!\left[\frac{T}{d}(\tfrac12\ln\rho-5\ln\ln\rho)\right]\right\rfloor .
 \label{eq:parameters}
\end{align}
Then~\eqref{eq:union} gives $\ln\eta\le-3T\ln\ln\rho+O(T)$. For $\eta<1/2$, $\Pr(\bigcup_{\Delta b\ge1}\mathcal B_{\Delta b})\le\eta/(1-\eta)<1$. Fix one realization of the code matrices outside the union. Denote the resulting admissible scheme by $\pi_\rho$.

\begin{proposition}[Distributed State Estimation MSE Bound]\label{prop:ach}
For sufficiently large $\rho$ and all sufficiently large $k$, the scheme
$\pi_\rho$ satisfies
\begin{equation}
  \mathcal{M}_{\max}(k)\le C_\rho(1+k)^{2N}\lambda_{\mathbf{A}}^{2k}F^{-2b(k)},
 \label{eq:blockrisk}
\end{equation}
where $\lambda_{\mathbf{A}}$ is the spectral radius of $\mathbf{A}$, and $C_\rho>0$ is a constant depending on $\rho$ but independent of $k$.
\end{proposition}
\begin{IEEEproof}
Fix a node $i$ and a block $b$. Condition on any initial state
$\mathbf x(0)$ with $\mathbf P_{\mathcal X}\mathbf x(0)\in[-b,b]^N$. Then
$\mathbf P_{\mathcal X}\mathbf x(0)\in\mathcal C_i(b)$ by~\eqref{eq:search}.
Since $\mathbf B_j\mathbf P_{\mathcal X}=\mathbf B_j$ at every node $j$,
$\mathbf P_{\mathcal X}\mathbf x(0)$ and $\mathbf x(0)$ yield the same
noiseless reception history. For a fixed candidate
$\mathbf x'(0)\in\mathcal C_i(b)$, let
$\Delta\mathbf r'_{i,1:b}\triangleq\col_{b'=1}^{b}\Delta\mathbf r'_{i,b'}$,
where $\Delta\mathbf r'_{i,b'}=\mathbf r'_{i,b'}(\mathbf x'(0))
-\mathbf r'_{i,b'}(\mathbf P_{\mathcal X}\mathbf x(0))$.
The stacked effective noise
$\boldsymbol{\xi}\triangleq\col_{b'=1}^{b}\boldsymbol{\xi}_{i,b'}$
is independent of $\mathbf x(0)$ and has covariance
$\mathbf I_b\otimes\boldsymbol{\Sigma}_i\preceq4\mathbf I$ by
Lemma~\ref{lem:transfer}.
The decoder in~\eqref{eq:nearest} can select a given candidate with an
incorrect quantization index history only if
$2\langle\boldsymbol{\xi},\Delta\mathbf r'_{i,1:b}\rangle
\ge\sqrt\rho\|\Delta\mathbf r'_{i,1:b}\|_2^2$.
By the scalar Gaussian tail bound, this condition holds with
probability at most $\exp(-\rho\|\Delta\mathbf r'_{i,1:b}\|_2^2/32)$.

Suppose the candidate's quantization index history first differs
from the true history at block $\ell+1$, with $\Delta b=b-\ell$.
The fixed code lies outside $\mathcal B_{\Delta b}$, so more than
$\tau\Delta b$ blocks each contribute more than $\delta^2$ to the
squared distance, giving $\|\Delta\mathbf r'_{i,1:b}\|_2^2\ge\tau\Delta b\,\delta^2$.
For fixed $\mathbf P_{\mathcal X}\mathbf x(0)$, each quantization index
difference history determines the candidate's quantization indices and
hence its noiseless reception history. By Lemma~\ref{lem:dist}(a), there
are at most $e^{C\Delta b}F^{d_i\Delta b}$ such histories. A union bound
using $d_i\le d$ gives a probability of at most $e^{-E_\rho\Delta b}$
that the decoded and true quantization index histories first differ
in block $\ell+1$, where
\begin{equation}
 E_\rho=\tau\rho\delta^2/32-d\ln F-C .
 \label{eq:reliable}
\end{equation}
Since $\tau\rho\delta^2/32=\Theta((\ln\rho)^3)$ and
$\ln F=\Theta((\ln\rho)^2)$, we have $E_\rho>2\ln F$ for sufficiently
large $\rho$.

If the decoded quantization indices agree with the true indices
through block $b$, the grid spacing $F^{-b}$ and the bounded left inverse of $\mathbf B$ on $\mathcal X$ give
$\|\hat{\mathbf{x}}_i(0\mid b)-\mathbf{P}_{\mathcal X}\mathbf{x}(0)\|_2=O(F^{-b})$.
If the indices first differ at block $b-\Delta b+1$ with $\Delta b<b$,
the same argument through block $b-\Delta b$ gives $O(F^{-(b-\Delta b)})$.
For $\Delta b=b$, the search box gives the bound $2\sqrt N\,b$.
Thus the conditional MSE in estimating $\mathbf P_{\mathcal X}\mathbf x(0)$
is at most
\begin{equation}
 C'_\rho(1+b)^2F^{-2b}\!
  \Big(1+\sum_{\Delta b=1}^b e^{-\Delta b(E_\rho-2\ln F)}\Big).
\end{equation}
The series is bounded and the bound holds uniformly over the initial
states under consideration. Averaging over $\mathbf x(0)$ gives an
MSE contribution of $O((1+b)^2F^{-2b})$ from inside the search box.

If $\mathbf P_{\mathcal X}\mathbf x(0)\notin[-b,b]^N$, then
$b<\|\mathbf P_{\mathcal X}\mathbf x(0)\|_2$. Since
$\|\hat{\mathbf x}_i(0| b)\|_2\le\sqrt N\,b$, the estimation error is
at most $(1+\sqrt N)\|\mathbf P_{\mathcal X}\mathbf x(0)\|_2$.
The squared norm of $\mathbf P_{\mathcal X}\mathbf x(0)$ has a finite
exponential moment since this vector is Gaussian. Thus the MSE contribution
from outside the search box is $e^{-\Omega(b^2)}=o(F^{-2b})$ at fixed $\rho$.

For all sufficiently large $k$, add the above two MSE contributions at
$b=b(k)$. The state estimation error satisfies
$\hat{\mathbf x}_i(k)-\mathbf x(k)=\mathbf A^k
(\hat{\mathbf x}_i(0\mid b(k))-\mathbf P_{\mathcal X}\mathbf x(0))$.
By the Jordan form of $\mathbf A$,
$\|\mathbf A^k\|_2^2=O((1+k)^{2(N-1)}\lambda_{\mathbf A}^{2k})$.
Using $b(k)\le k$ and taking the maximum over nodes, we obtain~\eqref{eq:blockrisk}.
\end{IEEEproof}

In~\eqref{eq:blockrisk}, the polynomial factor contributes zero to
the decay exponent and $b(k)/k\to 1/(T+D)$. Using the parameters
in~\eqref{eq:parameters}, the scheme $\pi_\rho$ therefore gives
\begin{equation}
 r^\star(\rho)\ge \frac{2\ln F}{T+D}-2\ln\lambda_{\mathbf{A}}
       \ge \frac{\ln\rho}{d}-O(\ln\ln\rho).
 \label{eq:ach}
\end{equation}
The second inequality uses $T=\lceil\ln\rho\rceil$, which gives
$\frac{T}{T+D}\ln\rho=\ln\rho-O(1)$ for fixed $D$.
This establishes the lower bound in~\eqref{eq:gap} and completes the
proof of Theorem~\ref{th:main}.

%% file: 6_conclusion.tex
\section{Conclusion}
\label{sec:conclusion}
We studied distributed state estimation for a collectively observable LTI dynamical system over a strongly connected Gaussian network and derived upper and lower bounds on the optimal distributed state estimation MSE decay exponent $r^\star(\rho)$ at high SNR that match up to an $O(\ln\ln\rho)$ gap. Combining a conditional mutual information converse at a bottleneck node with a deterministic coded amplify-and-forward scheme, we showed that both bounds have the same leading term \((\ln\rho)/d\). Future work includes narrowing the gap between the bounds, reducing decoding complexity, and extending the analysis to more complex time-varying wireless channels or communication networks.